\ifdefined\pdfoutput\pdfoutput=1\fi
\RequirePackage{iftex}
\ifXeTeX\PassOptionsToPackage{xetex}{hyperref}\fi
\documentclass[a4paper,onecolumn,unpublished,nopdfoutputerror]{quantumarticle}
\usepackage[T1]{fontenc}
\usepackage[utf8]{inputenc}
\usepackage{amsmath,amssymb,amsthm,graphicx,booktabs}
\usepackage[colorlinks=true,allcolors=blue]{hyperref}

\newtheorem{theorem}{Theorem}
\newtheorem{lemma}{Lemma}
\newtheorem{corollary}{Corollary}
\theoremstyle{definition}

\newcommand{\ket}[1]{|#1\rangle}
\newcommand{\bra}[1]{\langle #1|}
\newcommand{\braket}[2]{\langle #1|#2\rangle}
\newcommand{\E}{\mathbb E}
\newcommand{\indep}{\perp\!\!\!\perp}

\begin{document}

\title{Exact limits of classical key distillation for Bell-diagonal states}

\author{Ansh Mishra}
\author{Aryan Senthilkumar}

\maketitle

\begin{abstract}
We determine the exact noise threshold of classical key distillation for several families of Bell-diagonal sources. Alice and Bob measure each copy of the state and may then use any two-way public discussion, together with private and public randomness. For every two-qubit Bell-diagonal state measured in a fixed basis, the threshold is that of repetition-code advantage distillation, so the criterion of Bae and Ac\'in is necessary as well as sufficient. As corollaries we obtain the exact key region of BB84 for arbitrary error rates $q_Z,q_X$, including the symmetric threshold of $20\%$, and of the six-state protocol under arbitrary Pauli noise. For depolarized qudits the threshold is $(d-1)/(d+\varphi)$ in every dimension $d$, where $\varphi$ is the golden ratio, although the state stays entangled up to $(d-1)/(d+1)$. For qutrits with depolarized bit errors we find the threshold when the two smaller phase-error weights are equal. When they differ, no converse built from a conditionally independent auxiliary variable can reach the advantage-distillation threshold: the obstruction is a Bargmann phase of the eavesdropper's states that the key-basis statistics do not determine, and two-basis qudit protocols run into a similar one. Our converses extend the auxiliary-variable method of Sun, Bhatti and Elkouss in two ways, by re-weighting the auxiliary variable and by letting it take values in subsets of the alphabet, and the best converse of this type is a semidefinite program. In every case we settle, the sources between the classical threshold and the entanglement threshold are entangled yet give no key under classical post-processing.
\end{abstract}

\section{Introduction}\label{sec:intro}

In quantum key distribution (QKD) the quantum part of the protocol is followed by a classical part: Alice and Bob estimate the noise, correct errors and remove what an eavesdropper, Eve, may know, using only public discussion~\cite{BB84,XuRMP20,Pirandola20}. How much noise this classical step can handle depends on what Alice and Bob are allowed to do. For BB84~\cite{BB84}, one-way error correction and privacy amplification tolerate a bit-error rate (QBER) of $11\%$~\cite{ShorPreskill}, or $12.4\%$ with noisy preprocessing~\cite{KGR05}. Two-way communication does better. Gottesman and Lo reached $18.9\%$~\cite{GL03}, and Chau showed that advantage distillation followed by one-way processing gives key for every QBER below $20\%$~\cite{Chau02}. At $25\%$ Eve can make the shared state separable, and then no protocol of any kind gives key~\cite{CLL04}. Below $25\%$ the state is entangled, and quantum operations before measurement still give key~\cite{DEJ96}. Between $20\%$ and $25\%$ there was no known classical protocol, and no proof that none exists.

This gap is an instance of a question raised by Gisin and Wolf~\cite{GisinWolf00}, by analogy with bound entanglement~\cite{HorodeckiBound98}: when two parties measure an entangled state, can the resulting secrecy always be extracted by public classical communication? Following Ref.~\cite{SBE26}, we say that a source shows \emph{bound secrecy} when the state is entangled, so that key can be obtained with quantum operations before measurement, while the measured data give zero key under every classical protocol. Bae and Ac\'in showed that advantage distillation followed by one-way processing fails above $20\%$ for BB84 and above $27.6\%$ for the six-state protocol, and gave the analogous statements for qudits~\cite{BaeAcin07}. Wider classes of two-way protocols were ruled out analytically and numerically~\cite{KhatriLutkenhaus17,Tsurumaru26}. Sun, Bhatti and Elkouss then proved that no classical protocol gives key from the six-state protocol with depolarizing noise above $(5-\sqrt5)/10$~\cite{SBE26}. Their proof introduced an auxiliary variable $J$ that makes Alice's and Bob's outcomes conditionally independent, together with operators that let Eve estimate any function of $J$ from her quantum system.

\subsection{Results}

\begin{figure}[t]
\centering
\includegraphics[width=0.92\textwidth]{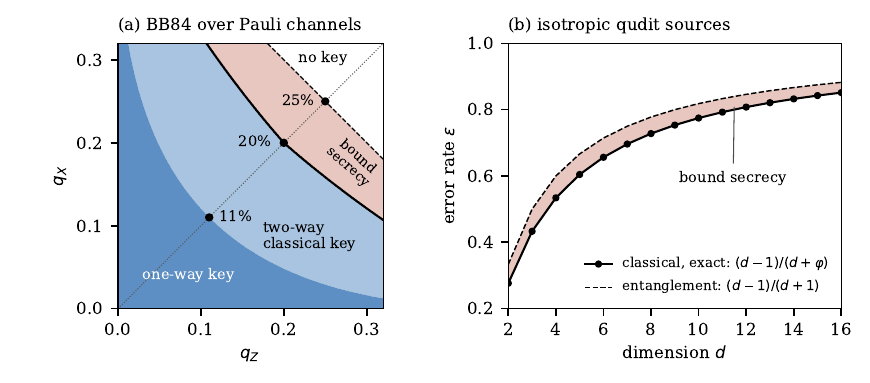}
\caption{Noise thresholds under classical post-processing.
(a) BB84 over all Pauli channels, as a function of the error rates $q_Z,q_X$. The dark region is where one-way key is known (Shor--Preskill rate), and the light blue region is where two-way classical key is possible. Its boundary (solid) is exact by Corollary~\ref{cor:bb84}. In the pink region the state is entangled (left of the dashed line $q_Z+q_X=1/2$) but no classical protocol gives key. The diagonal shows $11\%$, $20\%$ and $25\%$ for symmetric noise.
(b) Depolarized qudit sources: the exact classical threshold $(d-1)/(d+\varphi)$ (Theorem~\ref{thm:qudit}) and the entanglement threshold $(d-1)/(d+1)$, with the region of bound secrecy between them.}
\label{fig:phase}
\end{figure}

We extend this method and use it to find the exact classical threshold for several families of Bell-diagonal sources (Table~\ref{tab:summary} and Fig.~\ref{fig:phase}).

For a two-qubit Bell-diagonal state measured in a fixed basis, the classical key rate is zero exactly when advantage distillation fails (Theorem~\ref{thm:qubit}). The construction of Ref.~\cite{SBE26} ties the weight of the auxiliary variable to Eve's overlap, which is possible only on the depolarizing line, and the main step is to decouple the two. Applied to the bases used in BB84 and in the six-state protocol, the theorem gives the exact key region of BB84 for arbitrary error rates $q_Z,q_X$, with the symmetric threshold of $20\%$ (Corollary~\ref{cor:bb84}), and of the six-state protocol under arbitrary Pauli noise (Corollary~\ref{cor:six}).

For depolarized qudits the threshold is $(d-1)/(d+\varphi)$ in every dimension $d$, with $\varphi$ the golden ratio (Theorem~\ref{thm:qudit}). Here the auxiliary variable takes values in subsets of the alphabet; auxiliary variables of the earlier form, a symbol or a flag, cannot reach the threshold for any $d\ge3$ (Lemma~\ref{lem:flag}).

For qutrits with depolarized bit errors and arbitrary phase-error weights, we find the threshold when the two smaller phase-error weights are equal (Theorem~\ref{thm:phase}). When they differ, no auxiliary-variable converse reaches the advantage-distillation threshold (Lemma~\ref{lem:phase}). What stands in the way is a Bargmann phase of Eve's states, which the key-basis statistics do not determine. Qudit protocols with two bases show a similar obstruction (Sec.~\ref{sec:twobasis}).

Every threshold we find is attained by the repetition-code advantage distillation of Maurer~\cite{Maurer93}. The converses are not only asymptotic: above the threshold, every protocol has secrecy error plus four times its correctness error at least $1/2$, at every block length. We found the constructions with a semidefinite program (Sec.~\ref{sec:sdp}).

\begin{table}[t]
\centering
\caption{Noise thresholds of classical post-processing for the sources and protocols treated here. ``Open'' marks the cases where we prove that converses of the auxiliary-variable type cannot reach the advantage-distillation threshold. Error rates are bit-error rates in the key basis.}
\label{tab:summary}
\small
\begin{tabular}{lcc}
\toprule
Source or protocol & Classical threshold & Entangled below\\
\midrule
BB84, symmetric noise & $20\%$ & $25\%$\\
BB84, error rates $q_Z,q_X$ & Corollary~\ref{cor:bb84} & $q_Z+q_X<\tfrac12$\\
Six-state, depolarizing noise & $27.6\%$ & $33.3\%$\\
Six-state, Pauli noise & Corollary~\ref{cor:six} & \\
Two-qubit Bell-diagonal, fixed basis & Theorem~\ref{thm:qubit} & \\
Depolarized qudits & $(d-1)/(d+\varphi)$ & $(d-1)/(d+1)$\\
Qutrit, equal smaller phase weights$^a$ & Theorem~\ref{thm:phase} & \\
Qutrit, unequal phase weights$^a$ & open & \\
Two-basis qudit QKD & open &\\
\bottomrule
\multicolumn{3}{l}{\footnotesize $^a$With depolarized bit errors.}
\end{tabular}
\end{table}

\subsection{Relation to other work}\label{sec:related}

All our converses rest on the technique of Sun, Bhatti and Elkouss~\cite{SBE26}. The first version of their paper (arXiv:2611.37185v1, 27 November 2026) proved the six-state converse on the depolarizing line, and in doing so introduced the two ideas we use throughout: the auxiliary variable and the contraction property. Lemma~\ref{lem:principle} below is their argument, stated for a general auxiliary variable and allowing public labels such as basis choices, and the proof in Appendix~\ref{app:lemma} follows theirs.

To our knowledge, the BB84 threshold of $20\%$ for all classical protocols was first established in the first version of the present work (arXiv:2612.06566v1, 3 December 2026), together with Theorem~\ref{thm:qubit} and the other results listed above. It was subsequently also obtained in the second version of Ref.~\cite{SBE26} (8 December 2026) and by Shi, Ling, Gu, Du and Ma~\cite{SLGDM26} (9 December 2026); both papers cite our work, and each contributes something of its own.

The second version of Ref.~\cite{SBE26} adds the converse for symmetric BB84 at $q\ge1/5$. It takes the attack $(1-2q,q,q,0)$ on the Bell basis and gives the auxiliary variable a weight different from Eve's overlap, which is the re-weighting of our Theorem~\ref{thm:qubit} applied to that attack. The authors mention that they learned of our work while finishing this extension.

Shi \emph{et al.}~\cite{SLGDM26} prove that the thresholds for BB84 and for the six-state protocol with equal error rates in the tested bases are $1/5$ and $(5-\sqrt5)/10$, and show achievability against general attacks. Their route is quite different from ours: they compare conditional entropies of Eve's binary-input pure-state channels with those of erasure channels. In one respect their protocol model is broader than ours, since Alice and Bob may hold preshared secret randomness, whose entropy is subtracted from the key length. As they point out, the conditional-independence argument of Ref.~\cite{SBE26} and of the present paper does not cover such protocols (see Sec.~\ref{sec:scope}). For a fixed key readout and an arbitrary Bell-diagonal two-qubit state, their Lemma~S1 gives the same zero-key condition as our Theorem~\ref{thm:qubit}. They also show that quantum operations by one party leave the BB84 and six-state thresholds unchanged, and that bilateral parity checks on two qubits per party give key from every entangled two-qubit state.

Neither paper contains the exact key region of BB84 for unequal error rates (Corollary~\ref{cor:bb84}), which we state explicitly together with the six-state region under arbitrary Pauli noise (Corollary~\ref{cor:six}), the qudit threshold in every dimension (Theorem~\ref{thm:qudit}) with the subset-valued auxiliary variables behind it, the qutrit phase-noise threshold (Theorem~\ref{thm:phase}), or the limits of the auxiliary-variable method in Sections~\ref{sec:flag}, \ref{sec:obstruction} and~\ref{sec:twobasis}.

\subsection{Organization}

Section~\ref{sec:setting} sets up the model, states the converse principle and its semidefinite form, and proves two general facts about certificates. Bell-diagonal qubit sources are treated in Sec.~\ref{sec:qubit}, and the BB84 and six-state corollaries are derived in Sec.~\ref{sec:protocols}. Section~\ref{sec:qudit} contains the qudit threshold and Sec.~\ref{sec:flag} the reason subsets are needed. Qutrit phase noise and the Bargmann-phase obstruction occupy Sec.~\ref{sec:qutrit}, and two-basis qudit protocols Sec.~\ref{sec:twobasis}. We close in Sec.~\ref{sec:discussion} with the scope of the converse, quantum post-processing and open problems. The appendices give the proof of the converse principle (Appendix~\ref{app:lemma}), the qudit calculations (Appendix~\ref{app:qudit}) and the numerical checks (Appendix~\ref{app:numerics}).

\section{Setting and the converse principle}\label{sec:setting}

\subsection{Sources and protocols}

A \emph{source} gives Alice and Bob symbols $X,Y$ from a finite alphabet, distributed according to $P(x,y)$, and gives Eve a pure state $\ket{e_{xy}}$ conditioned on $(X,Y)=(x,y)$. This is the situation after Alice and Bob measure a bipartite state $\rho_{AB}$ and Eve holds its purification. We write $Z=(X,Y)$ and $\ket{e_z}=\ket{e_{xy}}$.

Alice and Bob receive $n$ independent copies of the source. Each round may carry a public label $\ell_i$, drawn independently of everything else, such as the pair of bases in BB84; the source may then depend on the label. Alice and Bob hold independent private randomness and may use public randomness, both independent of the source. They may communicate over an authenticated public channel in any number of rounds, in either direction, and may abort. Eve sees the whole transcript $T$, which includes the labels, the public randomness, all messages and the acceptance decision. On acceptance, Alice and Bob output keys $K_A,K_B\in\{0,1\}^\ell$, with $\ell\ge1$. As in Ref.~\cite{SBE26}, we use the correctness error and the trace-distance secrecy error, both conditioned on acceptance:
\begin{equation}
\epsilon_{\rm cor}=\Pr[K_A\neq K_B\,|\,\mathrm{pass}],\qquad
\epsilon_{\rm sec}=\tfrac12\big\|\sigma_{K_AE^nT|\mathrm{pass}}-\tau_\ell\otimes\sigma_{E^nT|\mathrm{pass}}\big\|_1 ,
\end{equation}
where $\tau_\ell$ is the uniform distribution on $\{0,1\}^\ell$. We do not allow preshared secret randomness. The \emph{classical key rate} of a source is the supremum of the rates $\ell/n$ achievable with $\epsilon_{\rm cor},\epsilon_{\rm sec}\to0$.

For a QKD protocol, a positive key rate means a positive rate secure against every attack consistent with the observed statistics. To show that the rate is zero it is therefore enough to exhibit one attack consistent with these statistics for which the resulting source has zero classical key rate. All our converses use attacks of this kind, in which Eve applies the same channel to each signal and keeps its purification.

\subsection{Achievability}

In repetition-code advantage distillation~\cite{Maurer93}, Alice picks a random symbol $c$ and announces the differences $X_i-c$ over a block of $N$ rounds. Bob subtracts the announced values from his symbols $Y_i$ and accepts the block only if all the results are equal, in which case their common value is his guess of $c$. On accepted blocks the remaining bit is processed with one-way error correction and privacy amplification. For a source with error rate $\epsilon\le1/2$ in which Eve's states on the equal-outcome pairs have overlap $s$, Bae and Ac\'in showed that this gives key for large $N$ if and only if~\cite{BaeAcin07}
\begin{equation}\label{eq:BA}
s^2>\frac{\epsilon}{1-\epsilon}.
\end{equation}
The qudit analogues are stated where they are needed. For BB84 and the six-state protocol, advantage distillation is secure against general attacks below these thresholds~\cite{Chau02}.

\subsection{The converse principle}

\begin{lemma}[converse principle, abstracted from Ref.~\cite{SBE26}]\label{lem:principle}
Consider a source and suppose a random variable $J$ jointly distributed with $Z=(X,Y)$ reproduces the law of $Z$ and satisfies $X\indep Y\,|\,J$. Write $W(j|z)=\Pr[J=j\,|\,Z=z]$, and suppose there are Hermitian operators $F_j$ on Eve's space such that, for every $z$ with $P(z)>0$:
\begin{itemize}
\item[(i)] $\bra{e_z}F_j\ket{e_z}=W(j|z)$, and $F_j\ket{e_z}=0$ whenever $W(j|z)=0$;
\item[(ii)] $\big\|\sum_jf(j)F_j\ket{e_z}\big\|^2\le\sum_jW(j|z)|f(j)|^2$ for every function $f$.
\end{itemize}
Then every protocol acting on $n$ copies of the source, for every $n$, has $\epsilon_{\rm sec}+4\epsilon_{\rm cor}\ge1/2$. In particular the classical key rate is zero. The same holds with public labels, if for each label a variable $J$ and operators $F_j$ with these properties are given.
\end{lemma}

Ref.~\cite{SBE26} proves this for one particular choice of $J$ and $F_j$, but the argument uses nothing beyond conditional independence and properties (i) and (ii); we give it in Appendix~\ref{app:lemma}. In outline, conditional independence given $J$ survives every round of public discussion, so given $J$ and the transcript, Bob's first key bit is independent of Alice's. Once Eve can estimate functions of $J$, she can therefore guess Alice's bit as well as Bob can. Properties (i) and (ii) say that the observable $\sum_jf(j)F_j$, measured on Eve's state, has the correct mean and no more variance than $f(J)$ itself, and since this is stable under tensor products it holds for functions of the whole string $J^n$.

We say that a pair $(J,F)$ satisfying the hypotheses of Lemma~\ref{lem:principle} \emph{certifies} the source. If $J$ takes values in a finite set, its law can be written as a mixture of product distributions $Q_j=p_A^{(j)}\otimes p_B^{(j)}$ with weights $\pi_j$, so that $P=\sum_j\pi_jQ_j$ and $W(j|z)=\pi_jQ_j(z)/P(z)$.

\subsection{Semidefinite form}\label{sec:sdp}

Let $U_z$ be the matrix whose columns are the vectors $F_j\ket{e_z}$, and let $D_z={\rm diag}_jW(j|z)$. Property (ii) says that $D_z-U_z^\dagger U_z\ge0$, which is equivalent to
\begin{equation}\label{eq:lmi}
\begin{pmatrix}I&U_z\\U_z^\dagger&D_z\end{pmatrix}\ge0 .
\end{equation}
Fix a finite list of candidate product distributions $Q_j$. Then $W(j|z)$ is linear in the weights $\pi_j$, and property (i) and Eq.~\eqref{eq:lmi} are jointly linear in the weights and in the operators $F_j$. Deciding whether some choice certifies the source is therefore a semidefinite feasibility problem. In practice we replace the identity block in Eq.~\eqref{eq:lmi} by $\kappa I$ and minimize $\kappa$; the source is certified by the chosen list of components if and only if the optimum satisfies $\kappa\le1$. We used this program to find all the constructions below; the proofs do not depend on it.

\subsection{Two general facts}

The first lets us combine certificates; we use it to extend Theorem~\ref{thm:phase} from the boundary of a region to the whole region.

\begin{lemma}[Eve-held labels]\label{lem:convex}
Let $\rho_{AB}=\sum_kp_k\rho^{(k)}_{AB}$, and suppose that each source $\rho^{(k)}$, measured in the same bases, is certified by some $J^{(k)}$ and $F^{(k)}_j$. Then the source $\rho_{AB}$ is certified as well.
\end{lemma}

\begin{proof}
All purifications of $\rho_{AB}$ are related by isometries on Eve's side, and Eve may apply any isometry. So we may take her purification to be $\ket\Psi=\sum_k\sqrt{p_k}\ket{\psi^{(k)}}_{ABE}\ket k_{E'}\ket k_{E''}$, where $\ket{\psi^{(k)}}$ purifies $\rho^{(k)}$. Given $Z=z$, Eve's state is $\ket{e_z}\propto\sum_k\sqrt{p_kP^{(k)}(z)}\,\ket{e^{(k)}_z}\ket k\ket k$. Let $J=(k,j)$, with $\Pr[J=(k,j)|z]=p(k|z)W^{(k)}(j|z)$, where $p(k|z)=p_kP^{(k)}(z)/P(z)$. Then $X\indep Y\,|\,J$. Set $F_{(k,j)}=F^{(k)}_j\otimes\ket k\bra k\otimes I$. Then $\bra{e_z}F_{(k,j)}\ket{e_z}=p(k|z)W^{(k)}(j|z)$, and $F_{(k,j)}\ket{e_z}=0$ whenever this weight vanishes. For (ii),
\begin{equation}
\Big\|\sum_{k,j}f(k,j)F_{(k,j)}\ket{e_z}\Big\|^2=\sum_kp(k|z)\Big\|\sum_jf(k,j)F^{(k)}_j\ket{e^{(k)}_z}\Big\|^2\le\sum_{k,j}p(k|z)W^{(k)}(j|z)|f(k,j)|^2 .
\end{equation}
\end{proof}

A pure product state is certified by a constant $J$ and $F=I$, since Eve's state does not depend on $z$. Every separable state is a convex combination of pure product states, so by Lemma~\ref{lem:convex} every separable state is certified, in agreement with Ref.~\cite{CLL04}.

The second limits what any certificate can do. It shows that the method never certifies a source on which advantage distillation works, and the obstruction of Sec.~\ref{sec:obstruction} starts from it.

\begin{lemma}[pairwise ceiling]\label{lem:ceiling}
Let $(J,F)$ certify a source. Then for every pair $x\neq y$ with $P(x,x)>0$ and $P(y,y)>0$,
\begin{equation}\label{eq:ceiling}
|\braket{e_{xx}}{e_{yy}}|^2\le\frac{P(x,y)+P(y,x)}{2\sqrt{P(x,x)P(y,y)}} .
\end{equation}
\end{lemma}

\begin{proof}
Write $e_x=e_{xx}$ and $W^x_j=W(j|xx)$. With $f\equiv1$, (ii) gives $\|\sum_jF_j\ket{e_x}\|\le1$, while (i) gives $\bra{e_x}\sum_jF_j\ket{e_x}=1$. Hence $\sum_jF_j\ket{e_x}=\ket{e_x}$. Let $a_j=\bra{e_y}F_j\ket{e_x}$, so that $\sum_ja_j=\braket{e_y}{e_x}$. By (i), $a_j=0$ unless $W^x_jW^y_j>0$. Condition (ii) at $xx$ says that $f\mapsto\sum_jf(j)F_j\ket{e_x}$ is a contraction from $L^2(W^x)$. Its adjoint applied to $\ket{e_y}$ gives $\sum_j|a_j|^2/W^x_j\le1$, and in the same way $\sum_j|a_j|^2/W^y_j\le1$. By Cauchy--Schwarz and $2/\sqrt{W^xW^y}\le1/W^x+1/W^y$,
\begin{equation}\label{eq:chain}
|\braket{e_y}{e_x}|^2\le\Big(\sum_j|a_j|\Big)^2\le\sum_j\frac{|a_j|^2}{\sqrt{W^x_jW^y_j}}\ \sum_j\sqrt{W^x_jW^y_j}\le\sum_j\sqrt{W^x_jW^y_j} .
\end{equation}
Finally $W^x_j=\pi_jQ_j(x,x)/P(x,x)$. Since $Q_j$ is a product, $Q_j(x,x)Q_j(y,y)=Q_j(x,y)Q_j(y,x)\le\big[\tfrac12(Q_j(x,y)+Q_j(y,x))\big]^2$, and summing over $j$ gives the claim.
\end{proof}

For a qubit source with error rate $\epsilon$ and equal-outcome overlap $s$, the right-hand side of Eq.~\eqref{eq:ceiling} is $\epsilon/(1-\epsilon)$, so a certificate requires $s^2\le\epsilon/(1-\epsilon)$. This is exactly the complement of Eq.~\eqref{eq:BA}. The results below show that for the sources in Table~\ref{tab:summary} marked with a theorem, this necessary condition is also sufficient.

\section{Bell-diagonal qubit sources}\label{sec:qubit}

A Pauli channel acting on half of $\ket{\Phi^+}$ gives the Bell-diagonal state
\begin{equation}
\rho=\lambda_1\Phi^++\lambda_2\Phi^-+\lambda_3\Psi^++\lambda_4\Psi^-,
\end{equation}
and Eve holds its purification. In the computational basis Eve's states are
\begin{align}
\ket{e_{bb}}&\propto\sqrt{\lambda_1}\ket1+(-1)^b\sqrt{\lambda_2}\ket2,\\
\ket{e_{b,1-b}}&\propto\sqrt{\lambda_3}\ket3+(-1)^b\sqrt{\lambda_4}\ket4 .
\end{align}
The error rate is $\epsilon=\lambda_3+\lambda_4$, and the overlap of Eve's states on the equal outcomes is $s=(\lambda_1-\lambda_2)/(\lambda_1+\lambda_2)$. Flipping Bob's bit maps $\epsilon\to1-\epsilon$ and exchanges $(\lambda_1,\lambda_2)$ with $(\lambda_3,\lambda_4)$, so we may assume $\epsilon\le1/2$.

\begin{theorem}\label{thm:qubit}
For every Bell-diagonal two-qubit state with $\epsilon\le1/2$, measured in the computational basis, the classical key rate is zero if and only if
\begin{equation}\label{eq:cond}
(\lambda_1-\lambda_2)^2\le(\lambda_1+\lambda_2)(\lambda_3+\lambda_4).
\end{equation}
When Eq.~\eqref{eq:cond} holds, every protocol has $\epsilon_{\rm sec}+4\epsilon_{\rm cor}\ge1/2$.
\end{theorem}

\begin{proof}
Condition~\eqref{eq:cond} is the complement of the Bae--Ac\'in criterion~\eqref{eq:BA}, since $s^2>\epsilon/(1-\epsilon)$ reads $(\lambda_1-\lambda_2)^2>(\lambda_1+\lambda_2)(\lambda_3+\lambda_4)$. When it fails, advantage distillation gives key. It remains to certify the source when Eq.~\eqref{eq:cond} holds.

\textit{Degenerate case.} Suppose $\lambda_1\lambda_2=0$. Then $s^2=1$, and Eq.~\eqref{eq:cond} holds only if $\epsilon=1/2$. In that case $X$ and $Y$ are independent and uniform, and the constant variable $J$ with $F=I$ is a certificate.

\textit{Generic case.} Let $\lambda_1\lambda_2>0$ and $\alpha=1-2\epsilon$. With probability $\alpha$ let $J$ be a uniform bit and set $X=Y=J$. Otherwise let $J=\perp$ and let $X,Y$ be independent and uniform. This reproduces the law of $(X,Y)$, satisfies $X\indep Y\,|\,J$, and gives
\begin{equation}
W(b|bb)=w:=\frac{\alpha}{\lambda_1+\lambda_2},\qquad W(\perp|bb)=1-w,\qquad W(\perp|b,1-b)=1 .
\end{equation}
Let $\ket{v_b}=(\ket{e_{bb}}-s\ket{e_{1-b,1-b}})/(1-s^2)$ be the reciprocal basis of the equal-outcome sector, so that $\braket{v_b}{e_{b'b'}}=\delta_{bb'}$ and $\|v_b\|^2=(1-s^2)^{-1}$. Set $F_b=w\ket{v_b}\bra{v_b}$ and $F_\perp=I-F_0-F_1$. Property (i) is immediate. For an unequal pair, $\sum_jf(j)F_j\ket{e_z}=f(\perp)\ket{e_z}$, and (ii) holds with equality. For $z=(b,b)$, put $\Delta=f(b)-f(\perp)$. Then $\sum_jf(j)F_j\ket{e_{bb}}=f(\perp)\ket{e_{bb}}+w\Delta\ket{v_b}$, and a short computation shows that the right-hand side of (ii) minus the left-hand side equals $w|\Delta|^2\,[1-w/(1-s^2)]$. This is non-negative for all $f$ if and only if $w\le1-s^2$. Substituting $w=(1-2\epsilon)/(1-\epsilon)$ and $s$, the condition $w\le1-s^2$ is Eq.~\eqref{eq:cond}. Lemma~\ref{lem:principle} completes the proof.
\end{proof}

In this construction the weight $w=W(b|bb)$ is set by the error rate and the overlap $s$ by the phase errors. Ref.~\cite{SBE26} takes $w=s$, which is possible only on the depolarizing line; choosing the two independently is what lets the converse meet advantage distillation on the whole Bell-diagonal simplex.

\section{BB84 and the six-state protocol}\label{sec:protocols}

Measurements in the $X$ or $Y$ basis are local Clifford rotations of the $Z$ measurement, and they permute the Bell states. The equal-outcome pair of Bell states is $\{\Phi^+,\Phi^-\}$ for $Z$, $\{\Phi^+,\Psi^+\}$ for $X$, and $\{\Phi^+,\Psi^-\}$ for $Y$ (with Bob flipping his $Y$ outcome). In both protocols the basis choices are announced, so we treat them as public labels. Lemma~\ref{lem:principle} then applies with label-dependent $J$ and $F_j$. Rounds with mismatched bases give independent uniform bits for every Bell-diagonal state, and are certified by $J=\perp$, $F_\perp=I$. A single attack $\lambda=(\lambda_1,\dots,\lambda_4)$ therefore gives zero classical key exactly when the analogue of Eq.~\eqref{eq:cond} holds in every basis used for key.

\begin{corollary}[six-state protocol]\label{cor:six}
For every Pauli channel with $\lambda_1$ the largest weight, the six-state protocol gives classical key if and only if
\begin{equation}\label{eq:six}
(\lambda_1-\lambda_j)^2>(\lambda_1+\lambda_j)(1-\lambda_1-\lambda_j)\quad\text{for some }j\in\{2,3,4\}.
\end{equation}
\end{corollary}

\begin{proof}
The six-state protocol estimates all four $\lambda_i$, so Eve has no freedom left, and by Theorem~\ref{thm:qubit} the question is whether some basis satisfies the Bae--Ac\'in criterion. Each basis pairs $\lambda_1$ with some $\lambda_j$. If $\lambda_1+\lambda_j\ge1/2$, the error rate in that basis is at most $1/2$ and the criterion is Eq.~\eqref{eq:six} for this $j$. If $\lambda_1+\lambda_j<1/2$, the error rate exceeds $1/2$, and Eq.~\eqref{eq:six} fails for this $j$ because $(\lambda_1-\lambda_j)^2\le(\lambda_1+\lambda_j)^2<(\lambda_1+\lambda_j)(1-\lambda_1-\lambda_j)$. After Bob flips his outcome, the relevant pair is the complementary one $\{k,l\}$, with weight $s=\lambda_k+\lambda_l>1/2$. Such a pair never satisfies the criterion: since $\lambda_k,\lambda_l\le\lambda_1\le1-s$, we have $|\lambda_k-\lambda_l|\le2-3s$, and $s\le2(1-s)$ gives $s\le2/3$. On $1/2<s\le2/3$ we have $s(1-s)-(2-3s)^2=-10s^2+13s-4>0$. So only pairs containing $\lambda_1$ can give key.
\end{proof}

For depolarizing noise Eq.~\eqref{eq:six} gives the threshold $(5-\sqrt5)/10\approx27.6\%$. Chau showed that this value is achievable~\cite{Chau02}, and Ref.~\cite{SBE26} proved the converse.

In BB84 only $q_Z=\lambda_3+\lambda_4$ and $q_X=\lambda_2+\lambda_4$ are observed, and Eve may choose $\lambda_4$. In the region $2q_X+q_Z\le1$, $2q_Z+q_X\le1$, increasing $\lambda_4$ increases both $|\lambda_1-\lambda_2|$ and $|\lambda_1-\lambda_3|$. So $\lambda_4=0$ is Eve's best choice against both bases at once, and advantage distillation gives key exactly when it gives key against this attack~\cite{BaeAcin07,Murta20}.

\begin{corollary}[BB84]\label{cor:bb84}
For all error rates $q_Z,q_X\le1/2$, BB84 gives classical key if and only if
\begin{equation}\label{eq:bb84}
(1-q_Z-2q_X)^2>q_Z(1-q_Z)\qquad\text{or}\qquad(1-q_X-2q_Z)^2>q_X(1-q_X).
\end{equation}
For symmetric noise the threshold is $q=1/5$. For $1/5\le q<1/4$ the state is entangled, but no classical protocol gives key.
\end{corollary}

\begin{proof}
Inside the region $2q_X+q_Z\le1$, $2q_Z+q_X\le1$, take the attack $\lambda=(1-q_Z-q_X,q_X,q_Z,0)$. Equation~\eqref{eq:cond} in the $Z$ and $X$ bases becomes the negation of the two conditions in Eq.~\eqref{eq:bb84}, so by Theorem~\ref{thm:qubit} and the label argument above this attack gives zero key whenever Eq.~\eqref{eq:bb84} fails. Conversely, if Eq.~\eqref{eq:bb84} holds, advantage distillation in the corresponding basis gives key against every attack consistent with $(q_Z,q_X)$. Outside this region, $q_Z+q_X>1/2$; Eve can then make the state separable, and Eq.~\eqref{eq:bb84} also fails there. For $q_Z=q_X=q$ the conditions read $10q^2-7q+1>0$, that is $q<1/5$.
\end{proof}

\section{Depolarized qudits}\label{sec:qudit}

Let $\omega=e^{2\pi i/d}$, let $\ket{\Phi_{mn}}=d^{-1/2}\sum_k\omega^{mk}\ket{k}\ket{k+n}$ be the generalized Bell basis, and consider the isotropic state
\begin{equation}
\rho=F\Phi_{00}+\mu\sum_{(m,n)\neq(0,0)}\Phi_{mn},\qquad F+(d^2-1)\mu=1,
\end{equation}
measured in the computational basis. Then $\Pr[X=Y=x]=p_0/d$ with $p_0=F+(d-1)\mu$, the error rate is $\epsilon=1-p_0$, and $\Pr[X=x,Y=y]=\mu$ for $x\neq y$. Eve's equal-outcome states $\ket{e_x}$ are equiangular, with $\braket{e_x}{e_{x'}}=g:=(F-\mu)/p_0$ for $x\neq x'$. Her error-outcome states are orthonormal and orthogonal to them (Appendix~\ref{app:qudit}). With $e:=d\mu/p_0$, advantage distillation gives key if and only if $g^2>e$~\cite{BaeAcin07}.

\begin{theorem}\label{thm:qudit}
In every dimension $d\ge2$, the depolarized qudit source has zero classical key rate if and only if $\epsilon\ge\epsilon^*_d$, where
\begin{equation}\label{eq:thr}
\epsilon^*_d=\frac{d-1}{d+\varphi},\qquad\varphi=\frac{1+\sqrt5}{2}.
\end{equation}
\end{theorem}

Equation~\eqref{eq:thr} is the condition $g^2=e$ written in terms of $\epsilon$ (Appendix~\ref{app:qudit}). Equivalently, it is the Bae--Ac\'in threshold $(d-1)(2d+1-\sqrt5)/[2(d^2+d-1)]$~\cite{BaeAcin07}. The values are $27.6\%$, $43.3\%$ and $53.4\%$ for $d=2,3,4$. The state is entangled, and therefore distillable, up to $\epsilon=(d-1)/(d+1)$~\cite{HorodeckiReduction}, so every dimension has an interval of bound secrecy (Fig.~\ref{fig:phase}b).

Theorem~\ref{thm:qudit} is a statement about the source. The natural protocol for it uses all $d+1$ mutually unbiased bases~\cite{BechmannPasquinucciPeres,CerfBourennane}. Complete sets of mutually unbiased bases are known when $d$ is a prime power, and their existence in other dimensions is open. Where they exist, the protocol's statistics match the isotropic source in every basis, and Eq.~\eqref{eq:thr} is its exact classical threshold. In other dimensions the theorem applies to any protocol whose parameter estimation certifies depolarizing noise, for example the entanglement-based protocol with full tomography.

\begin{proof}
For $d=2$ this is the depolarizing case of Theorem~\ref{thm:qubit}. Let $d\ge3$. If $\epsilon<\epsilon^*_d$, advantage distillation gives key. It remains to show zero key for $\epsilon\ge\epsilon^*_d$.

\textit{Reduction to the threshold.} A depolarizing channel on Bob's qudit maps the isotropic family to itself and increases $\epsilon$. If Eve applies this channel and keeps its environment, Alice's and Bob's data are data that Bob could have produced from the less noisy source by local randomization, while Eve holds more. So zero key at $\epsilon^*_d$ implies zero key for every larger $\epsilon$ reachable in this way, which covers all sources with $F\ge1/d^2$. The remaining sources have $F<1/d^2\le1/d$, so they are separable and have no key~\cite{CLL04}. At $\epsilon^*_d$ one finds $g=1/\varphi$ and $e=g^2$ in every dimension, and below we use $g^2+g=1$.

\textit{The certificate.} Let $J$ take values in the nonempty subsets $S$ of $\{0,\dots,d-1\}$, and given $J=S$ let $X,Y$ be independent and uniform on $S$. Then $X\indep Y\,|\,J$. We use singletons, all subsets of a single size $k$, and the full set, with
\begin{equation}\label{eq:weights}
k=\lfloor gd+2g^2\rfloor,\qquad\alpha_k=\frac{g^4}{\binom{d-3}{k-2}},\qquad\alpha_d=g^3-g^4\frac{k-2}{d-k},
\end{equation}
and $\alpha_1=1-\binom{d-1}{k-1}\alpha_k-\alpha_d$. A subset $S$ gets probability $\pi_S=\alpha_{|S|}|S|^2p_0/d$.

The weights are non-negative. For $d\ge3$ we have $2\le k\le d-1$. The bound $k\le gd+2g^2$ is equivalent to $(k-2)/(d-k)\le\varphi$, which gives $\alpha_d\ge0$. A Vandermonde identity gives $\alpha_1=4g-2-g^4(d-k-1)/(k-1)$, and since $(d-k-1)/(k-1)\le g$ we get $\alpha_1\ge4g-2-g^5\approx0.38$ (Appendix~\ref{app:qudit}).

The mixture reproduces the source. Its diagonal entries are $\sum_{S\ni x}\pi_S/|S|^2=\frac{p_0}{d}\sum_k\binom{d-1}{k-1}\alpha_k=\frac{p_0}{d}$, where the sum runs over $k\in\{1,k,d\}$, and its off-diagonal entries are $\frac{p_0}{d}\sum_k\binom{d-2}{k-2}\alpha_k=\frac{p_0}{d}(g^4+g^3)=\frac{p_0}{d}g^2=\frac{p_0}{d}e=\mu$. The conditional law is $W(S|xx)=\alpha_{|S|}$ for $S\ni x$, and $W(S|xy)=\alpha_{|S|}/e$ for $S\ni x,y$ with $x\neq y$.

For the operators, let $\ket{v_a}$ be the reciprocal basis of the equal-outcome sector, $\braket{v_a}{e_b}=\delta_{ab}$, and set
\begin{equation}
F_S=\sum_{a,b\in S}\alpha_{|S|}\big[\delta_{ab}+\varphi(1-\delta_{ab})\big]\ket{v_a}\bra{v_b}+\sum_{x\neq y,\ x,y\in S}W(S|xy)\,\ket{e_{xy}}\bra{e_{xy}} .
\end{equation}
Each $F_S$ is Hermitian, annihilates $\ket{e_z}$ for $z\notin S\times S$, and satisfies $\bra{e_z}F_S\ket{e_z}=W(S|z)$. So (i) holds.

On an error outcome, $\sum_Sf(S)F_S\ket{e_{xy}}=\E[f(J)\,|\,xy]\,\ket{e_{xy}}$, and (ii) is Jensen's inequality.

On an equal outcome $x$, $F_S\ket{e_x}=\sum_am^S_a\ket{v_a}$ with $m^S=\alpha_{|S|}(\delta_x+\varphi\mathbf 1_{S\setminus x})$. Since $\braket{v_a}{v_b}=(G^{-1})_{ab}$, where $G=(1-g)I+g\mathbf1\mathbf1^T$ is the Gram matrix of the $\ket{e_x}$, condition (ii) at $xx$ is equivalent to $A\le G$, with
\begin{equation}
A=\sum_{S\ni x}\frac{m^S(m^S)^T}{\alpha_{|S|}} .
\end{equation}
We claim $A=G$. Both matrices are invariant under the permutations that fix $x$. On the $(d-2)$-dimensional subspace orthogonal to $\delta_x$ and $\mathbf1$, $G$ acts as $1-g$ and $A$ as $\varphi^2\sum_k\binom{d-3}{k-2}\alpha_k=\varphi^2g^4=1-g$. On the span of $\delta_x$ and $\mathbf 1_{[d]\setminus x}/\sqrt{d-1}$, the entries of $A$ are
\begin{gather}
A_{11}=\sum_k\tbinom{d-1}{k-1}\alpha_k=1,\qquad
A_{12}=\varphi\sqrt{d-1}\sum_k\tbinom{d-2}{k-2}\alpha_k=g\sqrt{d-1},\nonumber\\
A_{22}=\varphi^2\Big[g^2+(d-2)\sum_k\tbinom{d-3}{k-3}\alpha_k\Big]=1+(d-2)g,
\end{gather}
which are the entries of $G$ (Appendix~\ref{app:qudit}). This proves the claim, and Lemma~\ref{lem:principle} applies.
\end{proof}

At the threshold the construction leaves no slack: on every equal outcome the map $f\mapsto\sum_Sf(S)F_S\ket{e_x}$ is a co-isometry onto the equal-outcome sector. We checked the construction directly in the full Hilbert space for $d\le10$, and checked the identity $A=G$ by enumerating all subsets in 60-digit arithmetic for $d\le14$ (Appendix~\ref{app:numerics}).

\section{Why subsets are needed}\label{sec:flag}

The construction of Ref.~\cite{SBE26} uses an auxiliary variable that is either a symbol, in which case $X=Y=J$, or a flag $\perp$. Its qudit version cannot reach the threshold.

\begin{lemma}\label{lem:flag}
Let $d\ge3$ and consider the depolarized qudit source. Suppose $J\in\{0,\dots,d-1\}\cup\{\perp\}$, with $X=Y=J$ when $J\neq\perp$. A certificate with such a $J$ exists if and only if
\begin{equation}\label{eq:flag}
(1-e)\big(1+(d-2)g\big)\le(1-g)\big(1+(d-1)g\big).
\end{equation}
At the advantage-distillation threshold this inequality fails.
\end{lemma}

\begin{proof}
Both the law of $J$ and the operators are forced. Given $J=\perp$, the pair $(X,Y)$ must be a product distribution $p_A\otimes p_B$ that produces the constant off-diagonal value $\mu$, so $p_A(x)p_B(y)$ is constant over $x\neq y$. For $d\ge3$, any two values $y,y'$ share a third value $x\notin\{y,y'\}$, which gives $p_B(y)=p_B(y')$. Hence $p_B$ is uniform, and likewise $p_A$, so the $\perp$ component is uniform with weight $d^2\mu$, and $W(x|xx)=1-d\mu/p_0=1-e$. The operator $F_x$ is Hermitian and, by (i), annihilates every $\ket{e_z}$ with $z\neq(x,x)$. These vectors span the orthogonal complement of $\ket{v_x}$, so $F_x=c\ket{v_x}\bra{v_x}$, and (i) gives $c=1-e$.

Taking $f=\delta_x$ in (ii) gives $(1-e)^2\|v_x\|^2\le1-e$, that is $(1-e)(G^{-1})_{xx}\le1$, and for $G=(1-g)I+g\mathbf1\mathbf1^T$
\begin{equation}
(G^{-1})_{xx}=\frac{1+(d-2)g}{(1-g)(1+(d-1)g)} .
\end{equation}
So Eq.~\eqref{eq:flag} is necessary. Conversely, if it holds, take $F_\perp=I-\sum_xF_x$. As in the proof of Theorem~\ref{thm:qubit}, the two sides of (ii) at $xx$ differ by $(1-e)|\Delta|^2[1-(1-e)\|v_x\|^2]$, with $\Delta=f(x)-f(\perp)$, and (ii) holds with equality on error outcomes.

At the advantage-distillation threshold $e=g^2$ and $g=1/\varphi$, so $1-e=g$. The left side of Eq.~\eqref{eq:flag} minus the right side is
\begin{equation}
g\big[1+(d-2)g\big]-g^2\big[1+(d-1)g\big]=g\big[1+(d-3)g-(d-1)g^2\big]=g(d-2)(2g-1),
\end{equation}
which is positive for $d\ge3$ because $2g-1=\sqrt5-2>0$.
\end{proof}

For $d=2$ the two sides agree, which is why the construction of Ref.~\cite{SBE26} reaches the six-state threshold. For $d=3$, Eq.~\eqref{eq:flag} gives $F/\mu\le(5+3\sqrt3)/2\approx5.10$, while advantage distillation works for all $F/\mu>(5+3\sqrt5)/2\approx5.85$; the semidefinite program over all operators reproduces the first value. So for $d\ge3$ the symbol-or-flag form cannot decide the threshold, and subset-valued auxiliary variables are enough.

\section{Qutrit phase noise}\label{sec:qutrit}

Now let $d=3$, keep the bit errors depolarized, $\lambda_{mn}=\mu$ for $n\neq0$, and let the phase-error weights $\lambda_{00},\lambda_{10},\lambda_{20}\ge0$ be arbitrary, with $p_0=\lambda_{00}+\lambda_{10}+\lambda_{20}$. Measured in the computational basis, $P(x,x)=p_0/3$ and $P(x,y)=\mu$ for $x\neq y$, so the statistics are those of the isotropic case with $e=3\mu/p_0$. Eve's equal-outcome states are $\ket{e_x}=p_0^{-1/2}\sum_m\sqrt{\lambda_{m0}}\,\omega^{mx}\ket{m,0}$, with Gram matrix $G_{xy}=\braket{e_x}{e_y}=\gamma_{y-x}$, where
\begin{equation}
\gamma_1=\gamma=\frac{\lambda_{00}+\omega\lambda_{10}+\omega^2\lambda_{20}}{p_0},\qquad\gamma_2=\bar\gamma .
\end{equation}
Her error-outcome states are orthonormal and orthogonal to the $\ket{e_x}$. The phase of
\begin{equation}
\gamma^3=\braket{e_0}{e_1}\braket{e_1}{e_2}\braket{e_2}{e_0}
\end{equation}
is the Bargmann invariant of Eve's three states. It has no effect on the key-basis statistics, yet it decides whether the auxiliary-variable method reaches the advantage-distillation threshold.

\subsection{Advantage distillation}

After a block of $N$ rounds of the repetition code, accepted blocks have Bob's error probability $O(e^N)$, so $H(K|B)=O(Ne^N)$. Eve's three states for the three key values have pairwise overlaps of modulus $|\gamma|^N$, so $H(K|E)=\Theta(|\gamma|^{2N})$. Blocks containing errors occur with relative probability $O(e^N)$. So one-way processing after advantage distillation gives key for large $N$ when $|\gamma|^2>e$, as in the analysis of Ref.~\cite{BaeAcin07}. Conversely, Lemma~\ref{lem:ceiling} shows that no certificate exists when $|\gamma|^2>e$, since its right-hand side equals $e$ here.

\subsection{Equal smaller phase-error weights}

\begin{theorem}\label{thm:phase}
If $\lambda_{00}\ge\lambda_{10}=\lambda_{20}$, the qutrit source has zero classical key rate if and only if
\begin{equation}\label{eq:phase}
(\lambda_{00}-\lambda_{10})^2\le3\mu(\lambda_{00}+2\lambda_{10}).
\end{equation}
\end{theorem}

Up to a cyclic relabelling of $m$, which is a local phase change, the hypothesis says that the two smaller phase-error weights are equal, or equivalently that $\gamma^3\ge0$. The isotropic qutrit is the case $\lambda_{10}=\mu$.

\begin{proof}
With $\lambda_{10}=\lambda_{20}$ the overlap $\gamma=(\lambda_{00}-\lambda_{10})/p_0$ is real and non-negative, and Eq.~\eqref{eq:phase} is $\gamma^2\le e$. If it fails, advantage distillation gives key.

\textit{The threshold.} Let $\lambda_{00}>\lambda_{10}>0$ and suppose $\gamma^2=e$. Then $\gamma\in(0,1)$ and $G=(1-\gamma)I+\gamma\mathbf1\mathbf1^T$ is invertible. Take $J=S\subseteq\{0,1,2\}$ nonempty, with $X,Y$ independent and uniform on $S$, and set
\begin{equation}
W_1=1-2e+\gamma^3,\qquad W_2=e-\gamma^3,\qquad W_3=\gamma^3,\qquad\pi_S=W_{|S|}|S|^2p_0/3 .
\end{equation}
Since $\gamma^3=e^{3/2}\le e$, and $1-2e+e^{3/2}$ is decreasing on $[0,1]$ with value $0$ at $e=1$, all weights are non-negative. The diagonal of the mixture is $\frac{p_0}{3}(W_1+2W_2+W_3)=p_0/3$, and the off-diagonal entries are $\frac{p_0}{3}(W_2+W_3)=\frac{p_0}{3}e=\mu$. So the mixture reproduces the source, with $W(S|xx)=W_{|S|}$ and $W(S|xy)=W_{|S|}/e$ for $x\neq y$ in $S$.

Let $K=I+(G-I)/e$, so that $K_{xx}=1$ and $K_{xy}=\gamma/e=1/\gamma$ for $x\neq y$. With $\ket{v_a}$ the reciprocal basis of the equal-outcome sector, define
\begin{equation}
F_S=\sum_{a,b\in S}W_{|S|}K_{ab}\ket{v_a}\bra{v_b}+\sum_{x\neq y,\ x,y\in S}W(S|xy)\,\ket{e_{xy}}\bra{e_{xy}} .
\end{equation}
For $\gamma=g$ this is the qutrit case of Theorem~\ref{thm:qudit}. Property (i) and the error outcomes are handled exactly as there. On the equal outcome $x=0$, (ii) is equivalent to $A\le G$ with $A=\sum_{S\ni0}m^S(m^S)^\dagger/W_{|S|}$ and $m^S_y=W_{|S|}K_{y0}\mathbf 1[y\in S]$. For $y\in\{1,2\}$,
\begin{gather}
A_{00}=W_1+2W_2+W_3=1,\qquad A_{0y}=(W_2+W_3)\frac{\gamma}{e}=\gamma,\nonumber\\
A_{yy}=(W_2+W_3)\frac{\gamma^2}{e^2}=1,\qquad A_{12}=W_3\frac{\gamma^2}{e^2}=\gamma .
\end{gather}
So $A=G$, and by cyclic symmetry the same holds at $x=1,2$. Lemma~\ref{lem:principle} applies.

\textit{The whole region.} Write the source as $(\lambda_{00},\lambda_1,\mu)$ with $\lambda_{10}=\lambda_{20}=\lambda_1$ and $\lambda_{00}+2\lambda_1+6\mu=1$. The set $R$ of points of this triangle ($\lambda_{00},\lambda_1,\mu\ge0$) with $\lambda_{00}\ge\lambda_1$ and $(\lambda_{00}-\lambda_1)^2\le3\mu(\lambda_{00}+2\lambda_1)$ is the intersection of the triangle, a half-plane and the preimage of a rotated second-order cone under an affine map. So it is convex and compact. Its boundary consists of the arc where equality holds, from $(\tfrac13,\tfrac13,0)$ to $(\tfrac13,0,\tfrac19)$, the segment of the edge $\lambda_1=0$ from $(\tfrac13,0,\tfrac19)$ to $(0,0,\tfrac16)$, and the segment $\lambda_{00}=\lambda_1$ back to $(\tfrac13,\tfrac13,0)$. Its extreme points are therefore the points of the arc and the vertex $(0,0,\tfrac16)$. The interior points of the arc are the threshold sources treated above. The endpoint $(\tfrac13,0,\tfrac19)$ is $\tfrac13\Phi_{00}+\tfrac19(I-\sum_k\ket{kk}\bra{kk})$. It is separable, being the average of $\ket\psi\bra\psi\otimes\ket{\bar\psi}\bra{\bar\psi}$ over $\ket\psi=3^{-1/2}\sum_ke^{i\theta_k}\ket k$ with independent uniform phases $\theta_k$. The endpoint $(\tfrac13,\tfrac13,0)$ is $\tfrac13\sum_k\ket{kk}\bra{kk}$, and the vertex is $\tfrac16\sum_{k,\,n\neq0}\ket{k,k+n}\bra{k,k+n}$; both are separable. Every point of $R$ is a finite convex combination of extreme points, so Lemma~\ref{lem:convex} certifies all of $R$.
\end{proof}

\subsection{Unequal phase-error weights: the Bargmann-phase obstruction}\label{sec:obstruction}

If the two smaller phase-error weights differ, the method falls short of advantage distillation.

\begin{lemma}\label{lem:phase}
In the setting of this section, suppose $|\gamma|^2=e>0$. Then a certificate exists if and only if $\gamma^3>0$.
\end{lemma}

\begin{proof}
If $\gamma^3>0$, a cyclic relabelling of $m$ makes $\gamma$ real and positive, so that $\lambda_{10}=\lambda_{20}<\lambda_{00}$. If $\lambda_{10}>0$, the construction in the proof of Theorem~\ref{thm:phase} applies. If $\lambda_{10}=0$, then $\gamma=e=1$ and the state is the separable endpoint $(\tfrac13,0,\tfrac19)$.

Conversely, suppose a certificate exists. For every pair $x\neq y$ the chain~\eqref{eq:chain} in the proof of Lemma~\ref{lem:ceiling} is a chain of equalities, since both ends equal $e$. Equality forces the following.
\begin{itemize}
\item[(a)] Equality in the last step forces $Q_j(x,y)=Q_j(y,x)$ for every $j$ with $W^x_jW^y_j>0$. It also forces every $j$ with $Q_j(x,y)+Q_j(y,x)>0$ to have $W^x_jW^y_j>0$.
\item[(b)] Equality in Cauchy--Schwarz gives $|a_j|=c\sqrt{W^x_jW^y_j}$ with $c>0$ for all such $j$, so every such $a_j$ is nonzero. Equality in $2/\sqrt{W^xW^y}\le1/W^x+1/W^y$ then gives $W^x_j=W^y_j$.
\item[(c)] Equality in $|\sum_ja_j|\le\sum_j|a_j|$ makes all $a_j$ share the phase of $\braket{e_y}{e_x}$. Together with $\sum_jW^x_j=e$ over these $j$, this gives $a_j=W^x_j\braket{e_y}{e_x}/e$.
\end{itemize}
From $W^x_j=W^y_j$ and $Q_j=p_A\otimes p_B$ we get $p_A(x)=p_A(y)$ and $p_B(x)=p_B(y)$. Combining this with (a) for all pairs, every component is either a point mass on a diagonal pair or uniform on $S\times S$ with $|S|\ge2$. For each pair, the components containing both points carry total weight $e$ at $xx$.

Now apply (ii) at $x=0$. Let $m^j_y=\bra{e_y}F_j\ket{e_0}$ and $D={\rm diag}_jW^0_j$. For $c\in\mathbb C^3$ and the vector $\ket\psi=\sum_yc_y\ket{e_y}$, so that $\|\psi\|^2=c^\dagger Gc$, (ii) and Cauchy--Schwarz give $|\sum_jf(j)\,c^\dagger m^j|^2\le\|\psi\|^2\sum_jW^0_j|f(j)|^2$ for all $f$. Taking the supremum over $f$ gives $c^\dagger Nc\le c^\dagger Gc$ with $N:=\sum_jm^j(m^j)^\dagger/W^0_j$. So $N\le G$, whether or not $G$ is invertible. By the above, $m^j_0=W^0_j$, $m^j_y=W^0_jG_{y0}/e$ for $y\in S_j\setminus\{0\}$, and $m^j_y=0$ otherwise. So $N_{00}=1=G_{00}$, $N_{y0}=G_{y0}$, and $N_{yy}=e\,|G_{y0}|^2/e^2=1=G_{yy}$. Hence $G-N$ has zero diagonal, and $G-N\ge0$ forces $N=G$. The remaining entry is $N_{12}=W_TG_{10}\overline{G_{20}}/e^2=W_T\bar\gamma^2/e^2$, where $W_T$ is the total weight of the full-set components. Setting it equal to $G_{12}=\gamma$ gives $W_T=\gamma^3e^2/|\gamma|^4=\gamma^3$. Since $W_T\ge0$ and $\gamma\neq0$, we get $\gamma^3>0$.
\end{proof}

Since $\arg\gamma^3$ is invariant under cyclic relabelling, $\gamma^3>0$ holds exactly when the two smaller of $\lambda_{00},\lambda_{10},\lambda_{20}$ are equal and strictly below the largest. So for $\lambda_{10}\neq\lambda_{20}$ with $\lambda_{00}$ the largest, no auxiliary variable reaches the advantage-distillation threshold, although advantage distillation itself is blind to the phase. The gap is not small. For $\lambda_{10}:\lambda_{20}=1:9$, the semidefinite program over uniform rectangular components certifies zero key only up to $\lambda_{00}/\mu\approx4.45$, while advantage distillation works beyond $5.55$ (Appendix~\ref{app:numerics}).

\section{Two-basis qudit protocols}\label{sec:twobasis}

Qudit protocols that use only two mutually unbiased bases~\cite{CerfBourennane} show a related obstruction. Eve's best attack against advantage distillation makes all her error-outcome states in a sector $\{(x,x+n)\}$ identical. This restricts the auxiliary variable severely.

\begin{lemma}\label{lem:forced}
Let $d\ge3$, and suppose that for each $n\neq0$ Eve's states $\ket{e_{x,x+n}}$ do not depend on $x$. Then for every auxiliary variable satisfying property (i) of Lemma~\ref{lem:principle}, each component $Q_j$ of the law of $(X,Y)$ is either a point mass on a diagonal pair $(x,x)$ or the uniform distribution on $[d]^2$, up to components that carry no weight on error pairs.
\end{lemma}

\begin{proof}
For $z=(x,x+n)$ the vector $F_j\ket{e_z}$ does not depend on $x$, so $W(j|x,x+n)=\bra{e_z}F_j\ket{e_z}$ is constant in $x$. All error pairs in a sector have the same probability, so the component $Q_j=p_A\otimes p_B$ has $p_A(x)p_B(x+n)=c_n$, independent of $x$, for every $n\neq0$. If some $c_n>0$, then $p_A$ and $p_B$ have full support, so every $c_n>0$. Comparing $n=1$ and $n=2$ gives $p_B(y)/p_B(y+1)=c_1/c_2$ for all $y$. Going once around the cycle forces this ratio to be $1$, so $p_B$ is uniform, and then $p_A$ is uniform as well. If every $c_n=0$, the component is supported on the diagonal, and being a product it is a point mass on some $(x,x)$.
\end{proof}

For the attack that is optimal against advantage distillation in the two-basis protocol, with weights $\lambda_{0n}=\lambda_{m0}=D/(d-1)$ for $m,n\neq0$ and $\lambda_{mn}=0$ otherwise, the hypothesis of Lemma~\ref{lem:forced} holds. The converse is therefore limited to the symbol-or-full-set dictionary. For $d=3$ this dictionary certifies zero key for $29.31\%\le D\le47.88\%$; at larger $D$ the condition fails again because $G$ becomes singular, which is irrelevant for the gap. Here the analytic condition $1-\tfrac32D\le9/[(1-2D)^{-1}+4D^{-1}]$ and the full semidefinite program agree to $10^{-4}$. Advantage distillation works for $D<27.39\%$~\cite{BaeAcin07}. For larger $d$ we find:
\begin{center}
\begin{tabular}{lcccc}
\toprule
$d$ & 3 & 4 & 5 & 6\\
\midrule
advantage distillation works below & $27.39\%$ & $31.38\%$ & $33.92\%$ & $35.71\%$\\
forced-dictionary converse from & $29.31\%$ & $34.25\%$ & $37.30\%$ & $39.36\%$\\
\bottomrule
\end{tabular}
\end{center}
For attacks with some $\lambda_{mn}>0$ ($m,n\neq0$) the hypothesis of Lemma~\ref{lem:forced} fails. In a scan at $D=28.5\%$ over 16 such attacks consistent with the two-basis statistics, the semidefinite program over rectangular components gave $\kappa>1$ in every case, with the smallest value at $\lambda_{mn}=0$. We have no proof that no other attack helps. Closing the gap needs either a converse beyond the auxiliary-variable method, a different attack, or a classical protocol that beats advantage distillation for two-basis qudit QKD.

\section{Discussion}\label{sec:discussion}

For every Bell-diagonal two-qubit source, for depolarized qudits in every dimension, and for qutrit sources with depolarized bit errors and equal smaller phase-error weights, the noise threshold of classical post-processing is that of repetition-code advantage distillation. More elaborate classical protocols may raise the key rate, but not the tolerable noise. For BB84, no improvement in classical error correction and privacy amplification can take the protocol beyond $20\%$ symmetric noise, a conclusion also reached, after the first version of this work, in Refs.~\cite{SBE26,SLGDM26}.

\subsection{Scope of the converse}\label{sec:scope}

The converse is a finite-size statement: above the threshold every protocol has $\epsilon_{\rm sec}+4\epsilon_{\rm cor}\ge1/2$, whatever the block length, and not only a vanishing rate. It is also a statement about attacks. For a protocol it suffices that one attack consistent with the observed statistics produces a certified source, and all our attacks act independently on each signal. Finally, the model gives Alice and Bob private and public randomness but no preshared secret randomness. Lemma~\ref{lem:principle} starts from the conditional independence of Alice's and Bob's local data given $J$, and shared secret randomness breaks it before the first message is sent. Shi \emph{et al.}~\cite{SLGDM26} point this out and treat that larger class of protocols, for BB84 and the six-state protocol with equal error rates, with an entropic argument that bounds the net key rate. Extending our results to that model would need an analogous entropic version of Lemma~\ref{lem:principle}, which we leave open.

\subsection{Quantum post-processing}

Above the classical threshold, the secrecy that the entanglement still carries can be reached only with quantum operations before measurement, such as entanglement distillation~\cite{DEJ96}. For BB84 a small quantum step is enough. One round of the two-copy recurrence protocol of Ref.~\cite{DEJ96}, followed by $Z$ and $X$ measurements and advantage distillation, gives key for every $q<1/4$ against every attack consistent with the data. In this case the advantage-distillation margin after the round is proportional to
\begin{equation}
\big(1-2q-2\lambda_4+8q\lambda_4-4\lambda_4^2\big)\big[(1-4q)(1-2q+2\lambda_4)+4\lambda_4^2\big]>0
\end{equation}
(see also Ref.~\cite{SGBE25}). So the whole bound-secrecy interval of BB84 becomes accessible with a memory that stores a single qubit per party, while no classical protocol can enter it. Shi \emph{et al.}~\cite{SLGDM26} prove the stronger statement that bilateral parity checks on two qubits per party give key from every entangled two-qubit state, and that quantum operations by only one party do not move the BB84 and six-state thresholds. These results complement the existence of bound information for bipartite classical distributions~\cite{PGR26}.

\subsection{Open problems}

The semidefinite converse applies to any source for which Eve's states are known. It can be run for other protocols used in practice, such as BB84 with unequal basis probabilities or high-dimensional encodings~\cite{Cozzolino19}, to find where classical post-processing stops for them. Two cases remain open even for the simple sources studied here: qutrit noise with unequal phase-error weights (Sec.~\ref{sec:obstruction}) and two-basis qudit protocols (Sec.~\ref{sec:twobasis}). In both, Eve's states carry structure that the key-basis statistics do not determine, and in both we proved that no auxiliary-variable converse reaches the advantage-distillation threshold against the relevant attack. Settling them requires either a converse of a different kind, or a classical protocol that does better than advantage distillation, for example by using correlations across rounds that are sensitive to the Bargmann phase.

\section*{Code availability}
The scripts used to find and check the constructions are available at \url{https://github.com/anshM123/BB84-Bound-Secrecy}.

\section*{Acknowledgments}
We thank the authors of Ref.~\cite{SBE26} for making their argument publicly available.

\appendix

\section{Proof of Lemma~\ref{lem:principle}}\label{app:lemma}

The argument is that of Sun, Bhatti and Elkouss~\cite{SBE26}. We write it out to make clear that it uses only the properties listed in Lemma~\ref{lem:principle}, and to include public labels.

\subsection{Model}
Each of $n$ rounds carries a public label $\ell_i$, drawn independently of everything else; the label may be trivial. Given the labels, round $i$ gives Alice $X_i$, Bob $Y_i$ and Eve a pure state $\ket{e^{\ell_i}_{z_i}}$, where $z_i=(x_i,y_i)$. Rounds are independent. Conditioned on $z^n$ and $\ell^n$, Eve's state is $\ket{e_{z^n}}=\bigotimes_i\ket{e^{\ell_i}_{z_i}}$.

Alice and Bob hold private randomness $R_A,R_B$ and may use public randomness $R$. These three are mutually independent and independent of the source. Each message is a function of the speaker's local view, the public randomness and the previous transcript. The complete transcript $T$ contains the labels, the public randomness, all messages, the acceptance decision and the output length. On the event $\mathrm{pass}$, which is determined by $T$, Alice and Bob output $K_A=k_A(U,T)$ and $K_B=k_B(V,T)$, where $U=(X^n,R_A)$ and $V=(Y^n,R_B)$.

For each label $\ell$ we are given a joint law of $(J,X,Y)$ that reproduces the source's law of $(X,Y)$ and satisfies $X\indep Y\,|\,J$, and Hermitian operators $F^{\ell}_j$ satisfying (i) and (ii) of Lemma~\ref{lem:principle} with $W^\ell(j|z)=\Pr[J=j\,|\,Z=z,\ell]$. All alphabets are finite.

\subsection{Step 1: conditional independence}
Conditionally on $(z^n,\ell^n)$, draw $J^n$ from $\prod_iW^{\ell_i}(j_i|z_i)$, using fresh randomness independent of $R_A,R_B,R$ and of Eve's system. This variable is used only in the analysis.

The triples $(J_i,X_i,Y_i)$ are independent across rounds and have the joint law above. Hence $X^n\indep Y^n\,|\,(J^n,\ell^n)$. Since $R_A$ and $R_B$ are independent of everything else, also $U\indep V\,|\,(J^n,\ell^n,R)$.

Each message restricts only the speaker's view. So for every transcript value $t$, the set of $(u,v)$ consistent with $t$ is a rectangle $\mathcal U_t\times\mathcal V_t$ (Ref.~\cite{BJKS04}, Lemma~6.7). Conditioning a product law on a rectangle keeps it a product law. Hence
\begin{equation}
U\indep V\,|\,(J^n,T),
\end{equation}
because $T$ contains $\ell^n$ and $R$. In particular the signs $\kappa_A=(-1)^{K_{A,1}}$ and $\kappa_B=(-1)^{K_{B,1}}$ of the first key bits satisfy $\kappa_A\indep\kappa_B\,|\,(J^n,T)$ on $\mathrm{pass}$.

\subsection{Step 2: the estimator and its moments}
For a real function $g$ on $\mathcal J^n$ let $H^{\ell^n}_g=\sum_{j^n}g(j^n)\bigotimes_iF^{\ell_i}_{j_i}$, which is Hermitian. For one round, the map $\mathcal C_z:f\mapsto\sum_jf(j)F_j\ket{e_z}$ is well defined on $L^2(W(\cdot|z))$, by the second part of (i), and is a contraction, by (ii). The $n$-round space $L^2(\prod_iW(\cdot|z_i))$ is the tensor product of the one-round spaces, and $H_g\ket{e_{z^n}}=(\bigotimes_i\mathcal C_{z_i})g$. Tensor products of contractions are contractions, so
\begin{align}
\bra{e_{z^n}}H_g\ket{e_{z^n}}&=\sum_{j^n}g(j^n)\prod_i\bra{e_{z_i}}F_{j_i}\ket{e_{z_i}}=\E[g(J^n)\,|\,z^n,\ell^n], \label{app-s1}\\
\bra{e_{z^n}}H_g^2\ket{e_{z^n}}&=\big\|(\textstyle\bigotimes_i\mathcal C_{z_i})g\big\|^2\le\E[g(J^n)^2\,|\,z^n,\ell^n]. \label{app-s2}
\end{align}
The first line uses the first part of (i).

\subsection{Step 3: Eve's guess}
Condition everything on $\mathrm{pass}$. For an accepted transcript $t$ define $g_t(j^n)=\E[\kappa_B\,|\,J^n=j^n,T=t]$, with any value in $[-1,1]$ on null events. Then $|g_t|\le1$. By Step 1,
\begin{equation}
\E[\kappa_A\,g_T(J^n)]=\E\big[\E[\kappa_A|J^n,T]\,\E[\kappa_B|J^n,T]\big]=\E[\kappa_A\kappa_B]. \label{app-s3}
\end{equation}
After seeing $T=t$, Eve measures $H_{g_t}$ in its eigenbasis and obtains a real outcome $h$. Conditioned on $(Z^n,\ell^n)=(z^n,\ell^n)$, Eve's state is $\ket{e_{z^n}}$, whatever the values of $R_A,R_B,R$, $T$ and the keys. Likewise $J^n$ is independent of $(T,\kappa_A)$ given $(Z^n,\ell^n)$. Combining these facts with Eqs.~\eqref{app-s1} and~\eqref{app-s2},
\begin{align}
\E[h\,|\,Z^n,T,\kappa_A]&=\E[g_T(J^n)\,|\,Z^n,T,\kappa_A],\\
\E[h^2\,|\,Z^n,T,\kappa_A]&\le\E[g_T(J^n)^2\,|\,Z^n,T,\kappa_A]\le1 .
\end{align}
Averaging and using Eq.~\eqref{app-s3},
\begin{equation}
\E[(\kappa_A-h)^2]=1-2\E[\kappa_Ah]+\E[h^2]\le2-2\E[\kappa_A\kappa_B]=4\Pr[\kappa_A\neq\kappa_B]\le4\epsilon_{\rm cor}.
\end{equation}
Let Eve guess $\hat\kappa=\mathrm{sign}(h)$, with $\mathrm{sign}(0)=+1$. A wrong guess forces $(\kappa_A-h)^2\ge1$, so by Markov's inequality $\Pr[\hat\kappa\neq\kappa_A]\le4\epsilon_{\rm cor}$.

\subsection{Step 4: secrecy}
The guessing procedure is a measurement on Eve's systems and the transcript, followed by a comparison with the first bit of $K_A$. Applied to the ideal state $\tau_\ell\otimes\sigma_{E^nT|{\rm pass}}$, it succeeds with probability exactly $1/2$. Trace distance bounds the difference of the success probabilities, so
\begin{equation}
\epsilon_{\rm sec}\ge(1-4\epsilon_{\rm cor})-\tfrac12 .
\end{equation}
This proves Lemma~\ref{lem:principle}. With variable output length, apply the argument to the first bit on the event that the key is non-empty. \hfill$\square$

\section{Calculations for depolarized qudits}\label{app:qudit}

\subsection{Eve's states}
Eve's purification is $\ket{\psi}=\sum_{m,n}\sqrt{\lambda_{mn}}\ket{\Phi_{mn}}_{AB}\ket{m,n}_E$, where $\lambda_{00}=F$ and $\lambda_{mn}=\mu$ otherwise. Since $\braket{x,y}{\Phi_{mn}}=d^{-1/2}\omega^{mx}\delta_{y,x+n}$, Eve's unnormalized conditional state for the outcome $(x,x+n)$ is
\begin{equation}
d^{-1/2}\sum_m\sqrt{\lambda_{mn}}\,\omega^{mx}\ket{m,n}.
\end{equation}
Different $n$ give orthogonal states. For $n\neq0$ all weights equal $\mu$, so the $d$ states with fixed $n$ are proportional to Fourier vectors and are orthonormal. For $n=0$ the normalized states $\ket{e_x}$ have $\braket{e_x}{e_{x'}}=p_0^{-1}\sum_m\lambda_{m0}\omega^{m(x'-x)}=(F-\mu)/p_0=g$ for $x\neq x'$.

\subsection{The threshold}
We have $g=(r-1)/(r+d-1)$ and $e=d/(r+d-1)$, where $r=F/\mu$. The condition $g^2=e$ reads $r^2-(d+2)r+1-d^2+d=0$, whose positive root is $r^*=(d+2+d\sqrt5)/2$. Then $r^*-1=d\varphi$ and $r^*+d-1=d\varphi^2$, so $g=1/\varphi$ and $e=1/\varphi^2=g^2$, independently of $d$. The error rate is $\epsilon=d(d-1)\mu=d(d-1)/(r+d^2-1)$, which at $r^*$ equals $(d-1)/(d+\varphi)$.

\subsection{Non-negativity of the weights}
Let $d\ge3$ and $k=\lfloor gd+2g^2\rfloor$. We use $g^2=1-g$, $g^3=2g-1$, $g^4=2-3g$ and $2g^2-2=-2g$.
\begin{enumerate}
\item \textit{Range of $k$.} Since $gd+2g^2\ge3g+2g^2>2.6$, we have $k\ge2$. Since $gd+2g^2<d$ for $d>2$, we have $k\le d-1$. Hence $\binom{d-3}{k-2}\ge1$ and $\alpha_k>0$.
\item \textit{$\alpha_d\ge0$.} This is equivalent to $(k-2)/(d-k)\le\varphi$, which rearranges to $k\le(\varphi d+2)/\varphi^2=gd+2g^2$.
\item \textit{$\alpha_1>0$.} By Vandermonde, $\binom{d-1}{k-1}=\binom{d-3}{k-1}+2\binom{d-3}{k-2}+\binom{d-3}{k-3}$. Using $\binom{d-3}{k-3}/\binom{d-3}{k-2}=(k-2)/(d-k)$ and $\binom{d-3}{k-1}/\binom{d-3}{k-2}=(d-k-1)/(k-1)$,
\begin{equation}
\binom{d-1}{k-1}\alpha_k+\alpha_d=g^4\frac{d-k-1}{k-1}+2g^4+g^3 .
\end{equation}
Since $2g^4+g^3=3-4g$, this gives $\alpha_1=4g-2-g^4\frac{d-k-1}{k-1}$. The floor gives $k>gd+2g^2-1$, so $k-1\ge g(d-2)$ and $d-k-1\le d-gd-2g^2=g^2(d-2)$. Hence $(d-k-1)/(k-1)\le g$ and
\begin{equation}
\alpha_1\ge4g-2-g^5\approx0.382>0 .
\end{equation}
\end{enumerate}
We also confirmed these inequalities numerically for every $3\le d\le2\times10^5$.

\subsection{The identity $A=G$}
Fix $x$ and write $r=[d]\setminus\{x\}$. Over the subsets $S\ni x$ of size $k$, $\sum_S\mathbf1_{S\setminus x}=\binom{d-2}{k-2}\mathbf1_r$, and $\sum_S\mathbf1_{S\setminus x}\mathbf1_{S\setminus x}^T$ has diagonal entries $\binom{d-2}{k-2}$ and off-diagonal entries $\binom{d-3}{k-3}$ on $r$. With $m^S=\alpha_k(\delta_x+\varphi\mathbf1_{S\setminus x})$,
\begin{equation}
A=\sum_k\Big[\tbinom{d-1}{k-1}\alpha_k\,\delta_x\delta_x^T+\varphi\tbinom{d-2}{k-2}\alpha_k(\delta_x\mathbf1_r^T+\mathbf1_r\delta_x^T)+\varphi^2\alpha_k\big(\tbinom{d-3}{k-2}I_r+\tbinom{d-3}{k-3}\mathbf1_r\mathbf1_r^T\big)\Big],
\end{equation}
where we used $\binom{d-2}{k-2}-\binom{d-3}{k-3}=\binom{d-3}{k-2}$. With the weights of Eq.~\eqref{eq:weights}, the three sums are
\begin{equation}
\sum_k\tbinom{d-3}{k-2}\alpha_k=g^4,\qquad\sum_k\tbinom{d-3}{k-3}\alpha_k=g^3,\qquad\sum_k\tbinom{d-2}{k-2}\alpha_k=g^4+g^3=g^2 .
\end{equation}
Hence
\begin{equation}
A=\delta_x\delta_x^T+g(\delta_x\mathbf1_r^T+\mathbf1_r\delta_x^T)+\varphi^2g^4I_r+\varphi^2g^3\mathbf1_r\mathbf1_r^T .
\end{equation}
Since $\varphi^2g^4=g^2=1-g$ and $\varphi^2g^3=g$, this equals $(1-g)I+g\mathbf1\mathbf1^T=G$. We also verified $A=G$ by summing over all subsets explicitly, in 60-digit arithmetic, for $3\le d\le14$.

\section{Numerical checks}\label{app:numerics}
The scripts in the code repository check the following.
\begin{itemize}
\item[(a)] For 6000 random Bell-diagonal states, in both BB84 bases, the operators of Theorem~\ref{thm:qubit} give a contraction if and only if Eq.~\eqref{eq:cond} holds.
\item[(b)] The two-copy identities~\eqref{app-s1} and~\eqref{app-s2}, for random $g$.
\item[(c)] The explicit qudit construction of Theorem~\ref{thm:qudit} in the full $d^2$-dimensional Hilbert space, for $d=2,\dots,10$. The decomposition is exact, (i) holds to $10^{-15}$, and the contraction norm equals $1$.
\item[(d)] The semidefinite program of Eq.~\eqref{eq:lmi} over all rectangular product components. It reproduces the qubit threshold $1/5$ for BB84 and gives the qutrit crossover in $[5.8531,5.8547]$, which contains $(5+3\sqrt5)/2=5.8541$.
\item[(e)] Qutrit noise with $\lambda_{mn}=\mu$ for $n\neq0$ and $(\lambda_{10},\lambda_{20})=(0.2\mu,1.8\mu)$. Over uniform rectangular components the program certifies zero key only up to $\lambda_{00}/\mu\approx4.45$, while advantage distillation works beyond $5.55$. With $(\mu,\mu)$, the isotropic case, it reproduces the threshold $5.854$.
\item[(f)] With the symbol-or-$\perp$ dictionary, the optimal qutrit converse is $F/\mu=(5+3\sqrt3)/2$, strictly below the advantage-distillation threshold.
\item[(g)] The explicit certificate of Theorem~\ref{thm:phase} in the full $9$-dimensional Hilbert space, at the threshold for $\lambda_{10}/\mu\in\{0.05,0.3,1,2,5,20\}$. The mixture reproduces $P$ to $10^{-16}$, (i) holds to $10^{-14}$, and the contraction norm equals $1$ to $12$ digits. For $\lambda_{10}=\mu$ the weights reduce to those of Theorem~\ref{thm:qudit}.
\item[(h)] For equal smaller phase-error weights the semidefinite program gives $\kappa>1$ just above the threshold of Theorem~\ref{thm:phase} (for example $\kappa=1.0083$ at $\lambda_{10}/\mu=2$, $\lambda_{00}/\mu=8.1$, where the threshold is $8$), as required by Lemma~\ref{lem:ceiling}. Adding random non-uniform product components to the dictionary at the unequal-weight point $(0.2\mu,1.8\mu)$, $\lambda_{00}/\mu=5$, leaves the optimal value unchanged ($\kappa=1.13025$), consistent with Lemma~\ref{lem:phase}.
\end{itemize}

\end{document}